\pdfoutput=1
\documentclass[12pt]{article} 

\usepackage[english]{babel}

\usepackage[letterpaper,top=2cm,bottom=2cm,left=3cm,right=3cm,marginparwidth=1.75cm]{geometry}

\usepackage[sorting=none,style=numeric]{biblatex}
\usepackage{amsmath}
\usepackage{booktabs}
\DeclareUnicodeCharacter{2212}{\ensuremath{-}}
\usepackage{graphicx}       
\usepackage[colorlinks=true, allcolors=blue]{hyperref} 
\usepackage{authblk}        
\usepackage{lineno}         

\usepackage{authblk}

\title{\textbf{Spontaneous Lipid Vesicle Formation Inside a Droplet Through an Evaporation--Hydration Cycle}}

\author[1,2]{Robab Jahangir}
\author[3]{Yufeng Zhai}
\author[4]{Vaishnav B}
\author[3,4]{Sarathlal Koyiloth Vayalil}
\author[3,5]{Stephan V. Roth}
\author[1,2]{Vahid Nasirimarekani\thanks{Corresponding author: \href{mailto:vahid.nasirimarekani@ds.mpg.de}{vahid.nasirimarekani@ds.mpg.de}}}

\affil[1]{Max Planck Institute for Dynamics and Self-Organization, Am Fassberg 17, 37077, Göttingen, Germany}
\affil[2]{Laboratory of Fluid Physics and Biocomplexity, Am Fassberg 17, 37077, Göttingen, Germany}
\affil[3]{Deutsches Elektronen-Synchrotron DESY, Notkestr. 85, 22607, Hamburg, Germany}
\affil[4]{Applied Science Cluster, UPES, Dehradun, Uttarakhand 248007, India}
\affil[5]{Department of Fibre and Polymer Technology, Division of Fibre Processes,
Teknikringen 56, SE-100 44 Stockholm, Sweden}

\date{}
\begin{document} 

\maketitle 
\setlength{\emergencystretch}{3em}
\begin{abstract}
Evaporation is a spontaneous physical process through which particles, molecules, and macromolecules can self-assemble into regular patterns. In nature, evaporation and hydration cycles can occur repeatedly. Here, we investigated the spontaneous formation of lipid vesicles through an evaporation-hydration cycle in the form of a sessile droplet. The \textit{in situ} Grazing Incidence Small-Angle X-ray Scattering (GISAXS) results show that the formation of a coffee ring in a sessile droplet leads to the self-organization of lipids into bilayers during the evaporation step. A subsequent hydration step, which induces solutal Marangoni flow on the lipid film, leads to the growth of giant lipid assemblies. The Marangoni flow alongside hydration-driven stress leads to various arrangements, such as myelin figures and lipid vesicles. This study thus shows that the evaporation-hydration cycle of small droplets containing lipids and solutes can facilitate the formation of lipid vesicles driven by physical phenomena. We foresee that these physical insights into spontaneous formation of lipid assemblies could serve as a useful model for protocell emergence, while also offering practical implications for the formation of lipid vesicles using droplet microfluidics.
\end{abstract}


\section*{Introduction}

Evaporation-hydration cycles play a fundamental role in nature by driving the water cycle, supporting ecosystems, and regulating climate through the transfer of heat and moisture~\cite{monteith1965evaporation}. Beyond these large-scale effects, evaporation also has a critical influence on processes at the micro- and nanoscale~\cite{tan2016evaporation}. As liquids evaporate, the resulting changes in concentration, flow dynamics, and surface tension can lead to the spontaneous formation of intricate patterns and structures~\cite{gerasimov2018kinetics}. These naturally emerging patterns, shaped by the interplay between evaporation rates, fluid motion, and particle interactions, are essential for various biological~\cite{gates1980evaporation} and geological processes~\cite{or2013advances}. Evaporation induced self-assembly (EISA) is also vital for advancing technologies in fields such as material science, nanotechnology, and biomedical engineering, where controlled deposition and self-assembly at small scales are crucial~\cite{lu1997continuous,brinker1999evaporation,grosso2004fundamentals,brinker2004evaporation}.

Evaporation is more pronounced in small volumes of liquid, such as droplets, either in the form of spherical droplets suspended in the air or droplets on a substrate, which are referred to as sessile droplets. When a droplet containing dispersed material evaporates on a solid substrate, the fluid flow inside the droplet transports suspended particles toward the contact line, leading to a characteristic ring-like deposition pattern~\cite{cho2025roulette, deegan1997capillary}. This effect is primarily driven by capillary flow~\cite{gelderblom2022evaporation}, where liquid replenishes the regions near the pinned contact line as evaporation proceeds more rapidly at the edges. As a result, the suspended particles accumulate at the periphery, forming a dense ring upon complete evaporation, so-called a "coffee ring". The coffee ring phenomenon has been employed in various applications, including material patterning, biosensing, and self-assembly of nanoparticles~\cite{mampallil2018review}.

The capillary flow can lead to accumulation and potentially self-assembly of dispersed particles, molecules, or macromolecules into well-defined patterns~\cite{li2016evaporative,wilson2023evaporation,zargartalebi2022self}. The nature of these ordered structures depends on several factors, including particle concentration, solute interactions, substrate properties, and environmental conditions such as temperature and humidity~\cite{shi2016two,almohammadi2023evaporation}. Additionally, these parameters play crucial roles in determining whether the deposition results in a uniform monolayer, multilayer stacking, or more complex hierarchical architectures. 

Lipids are one of the most important macromolecules in biology, biotechnology, and also in the origin of life, whereby other macromolecules can be encapsulated in lipid vesicles~\cite{nagle2000structure,castellana2006solid}. Evaporation is capable of self-assembling lipid molecules into bilayer structures, an essential step in the formation of lipid vesicles. This process is typically created by dispersing lipids in an organic solvent (such as chloroform), followed by solvent evaporation to deposit a thin, uniform lipid layer onto a solid substrate, such as a glass slide or a polymeric surface~\cite{zagnoni2012miniaturised}. Upon complete solvent removal, the resulting dry lipid film consists of stacked lipid molecules in an ordered or semi-ordered arrangement, with their hydrophilic head groups exposed to the environment and hydrophobic tails interacting in a lamellar structure~\cite{nagle2000structure,chattopadhyay2021hydration}. 

Hydration, accompanied by the application of external forces, can transform dried lipid bilayers into lipid assemblies such as vesicles. During the hydration step, water molecules penetrate into the lipid bilayers, causing swelling and detachment. External forces fold these bilayers into unilamellar or multilamellar vesicles, driven by the hydrophobic effect and the minimization of free energy~\cite{rand1989hydration,hope1986generation}. The size, uniformity, and lamellarity of the resulting vesicles depend on factors such as hydration time, temperature, ionic strength, and applied external energy (e.g., vortexing, sonication, thermal energy, or electrical field)~\cite{vsegota2006spontaneous,grimaldi2016lipid}.

\begin{figure}[h!]
    \centering
    \includegraphics[width=\textwidth]{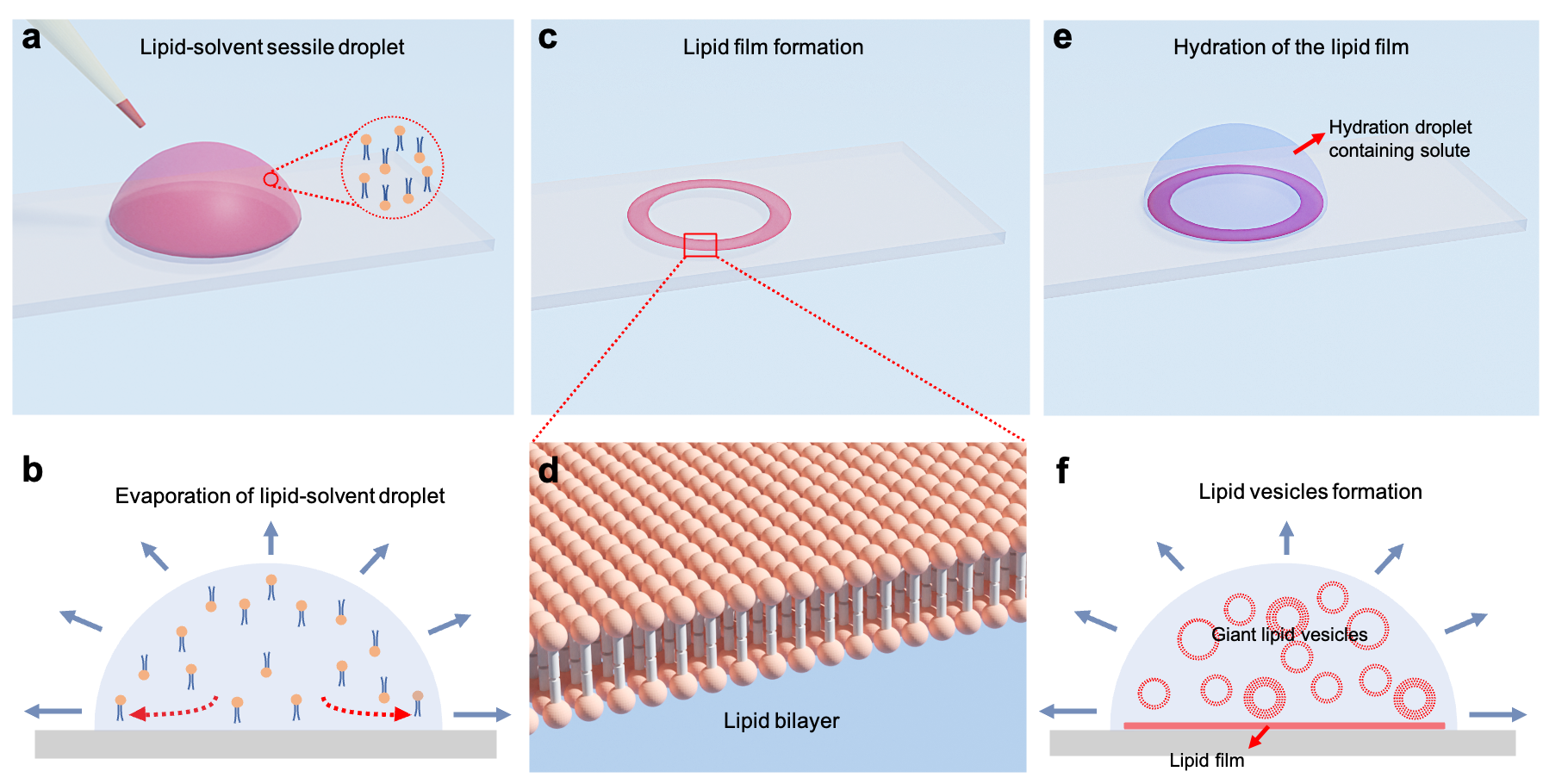}
    \caption{Graphical demonstration of the experimental study for the spontaneous and unmediated formation of lipid vesicles by an evaporation-hydration cycle. a,b) Evaporation of the lipid-solvent sessile droplet on the substrate and presence of capillary flow towards the droplet's contact line. c,d) Formation of the lipid film as a coffee ring and potential self-assembly into lipid bilayers. e,f) Hydration of the lipid film in the form of a sessile droplet on top of the lipid film, and potential formation of the giant lipid vesicles inside the droplet.}
    \label{Fig1}
\end{figure}

Lipid assemblies formed by an evaporation-hydration process often require controlled drying and hydration steps, achieved by external manipulation~\cite{lasic1988mechanism,walde2010giant}. Here, we have investigated the spontaneous and unmediated formation of giant lipid assemblies as the result of a trivial evaporation-hydration cycle. In other words, we asked the question whether a single spontaneous evaporation-hydration cycle is sufficient to form complex giant lipid assemblies. We considered using small amounts of liquid in the form of sessile droplets in which evaporation-induced flows are pronounced (Figure~\ref{Fig1}). In this context, we hypothesised that an evaporation-hydration cycle in the form of a sessile droplet could lead to self-assembly of lipids into bilayer structures in the evaporation step (Figure~\ref{Fig1}a-d), and eventually into lipid assemblies such as vesicles in the subsequent hydration step (Figure~\ref{Fig1}e-f). In this study, we therefore show how a sequential evaporation-hydration cycle of droplets containing lipid and solutes can lead to the spontaneous formation of lipid bilayers and giant lipid assemblies.

\section*{Results and Discussion}

\subsection*{Lipid concentration regulates evaporation-induced pattern formation}

Given that the lipid film is the essential step for vesicle formation, we first examined the drying pattern of the lipid solution on a glass substrate coated with a polymer-brush, Poly(L-lysine)-graft-poly(ethylene glycol) (PLL-g-PEG, see Experimental Section). The coating is applied to minimize the attachment of the lipid to the substrate and facilitate formation of the bilayers. In this context, two different lipid concentrations (namely, 54.5 mM and 5.5 mM) were investigated to understand the role of lipid concentration on the dried lipid pattern. We used a mixture of Palmitoyloleoylphosphatidylcholine (POPC) and Dioleoylphosphatidylserine (DOPS) lipids for lipid bilayer formation, along with the Texas Red−1,2-dihexadecanoyl-\textit{sn}-glycero-3-phosphoethanolamine (TR−DHPE) for microscopy purposes.

\begin{figure}[h!]
    \centering
    \includegraphics[width=\linewidth]{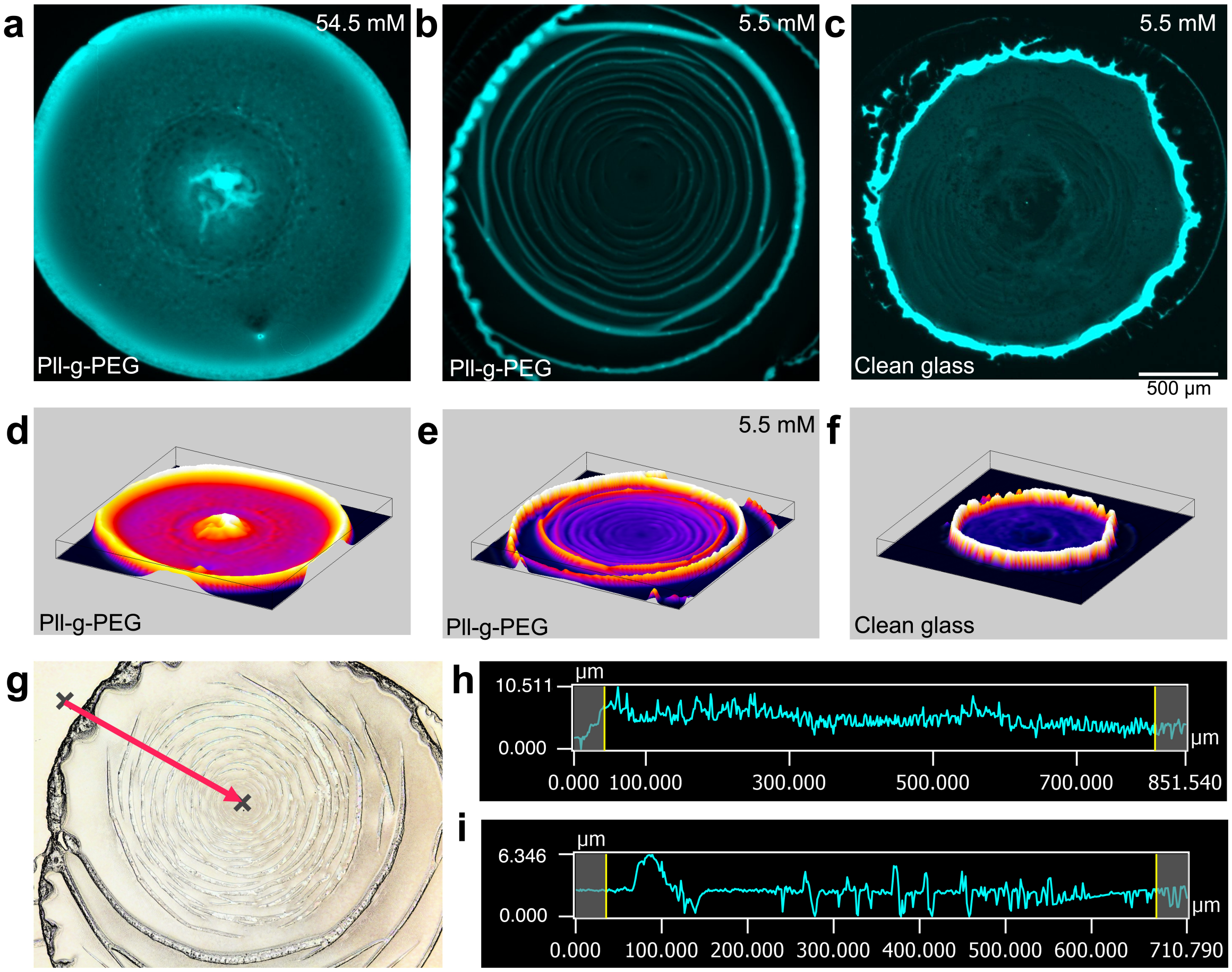}
    \caption{Dried lipid films as the result of evaporation of the lipid-solvent sessile droplets.   
    a,b) Fluorescence microscopy images of dried lipid films on a polymer-brushed substrate at molar concentrations of 54.5 mM and 5.5 mM, respectively.
    c) Fluorescence microscopy images of dried lipid films, 5.5 mM, on a clean glass surface. d-f) 3D surface plots of the lipid film shown in panels a-c, representing an optical reconstruction of the pattern's topology. g) Representative profilometer image of a dried lipid pattern on PLL-g-PEG-coated glass formed at a concentration of 5.5~mM (red arrows indicate the scanning direction). h) Height profile of the lipid deposition pattern on PLL-g-PEG-coated glass at 54.5~mM, showing elevated boundaries and a gradual decrease toward the center. i) Height profile corresponding to panel~(g) (5.5~mM), showing a pronounced edge peak followed by periodic height oscillations toward the center.}
    \label{Fig2}
\end{figure}

The deposition pattern of the lipid droplet appears as a function of the initial lipid concentration of the lipid-solvent droplet.
At a relatively higher concentration of lipid (54.5 mM), the typical ring-like deposition is observed. However, a thin deposition of the lipid along with a cluster in the center of the droplet appears (Figure~\ref{Fig2}a,d). By decreasing the concentration of the lipid in an order of magnitude ($\sim$ 5.5 mM), we have observed a discrete multiple ring pattern on the substrate (Figure~\ref{Fig2}b,e). Seemingly, an initial ring was formed in the early stages of evaporation. As the droplet was shrinking over time, the symmetry of the initial ring was broken by a local pinning of the lipid pattern, which resulted in the formation of a discrete and asymmetric deposition of the lipid molecules following similar deposition patterns as
found earlier~\cite{roth2010spatially}. This pattern was only formed on the polymer-brushed substrate. The drying pattern of the same lipid concentration on a glass substrate without polymer-brush coating shows a typical coffee ring pattern (Figure~\ref{Fig2}c,f). Profilometry measurements further revealed that the thickness and pattern of the dried lipid film depend on the initial lipid concentration and substrate preparation. On the glass substrate coated with polymer brushes, the film thickness increased from 6±1 $\mu$m at 5.5 mM to 10±1 $\mu$m at 54.5 mM, at its highest values (Figure~\ref{Fig2}g-h). For the 5.5 mM formulation, measurements were also performed on clean glass to assess the influence of the substrate coating on film formation, showing a typical ring deposition pattern (Figure~S1).

In multiple ring deposition, the distance between the rings decreases in the direction of the droplet centre (Figure~\ref{Fig2}g,i). The lipid-solvent droplet shrinks faster throughout evaporation towards the droplet center as the surface area to volume ratio increases. Although the physics of the mechanism that breaks the symmetry of the lipid film in relatively lower lipid concentrations could be a separate study, we assume that lipid-solvent shows a slip-stick regime on the polymer-brushed substrate~\cite{hartmann2024drops,maheshwari2008coupling}. Therefore, throughout the contraction of the droplet, as a result of a rapid and inhomogeneous evaporation, the symmetry breaks and the asymmetric multiple ring pattern is formed, as reported for other liquids such as liquid crystals~\cite{xiao2022generation,mondal2020patterning}.

As an important parameter in the evaporation of the lipid-solvent droplet, in our experiments humidity does not affect the characteristic pattern of the lipid molecules to a great extent. Similar patterns were observed in high vapor pressures ($\sim $90\% RH) in comparison to room ambient air experiments. This is mainly due to the fact that the solvent used in the lipid droplet, chloroform, is highly volatile (boiling point at 61$^\circ$C). The evaporation of the lipid solvent occurs in ambient air within seconds and at high vapor pressure within tenths of a second. Hence, the overall pattern formation does not change with respect to the vapor pressure changes. 

\subsection*{\textit{in-situ} GISAXS reveals stacked lipid bilayer structures in the coffee-ring pattern}

\begin{figure}[h!]
    \centering
    \includegraphics[width=\linewidth]{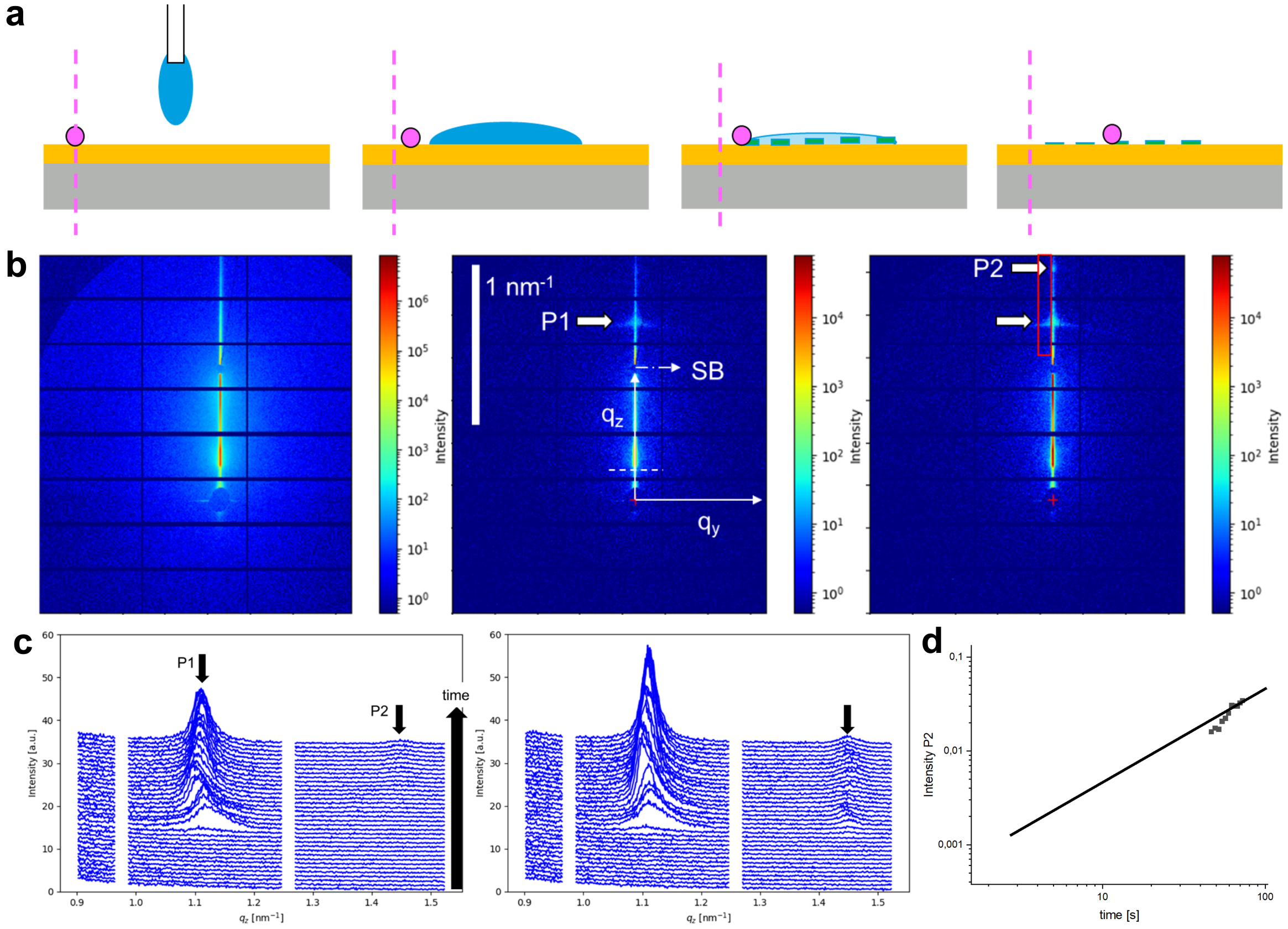}
    \caption{\textit{in-situ} GISAXS measurements of the evaporation lipid-solvent droplet. a) Scheme of the droplet deposition and scanning GISAXS method. The X-ray beam is indicated by the pink circle and the scan direction is from left to right. After deposition of the droplet, the solvent starts to evaporate. Subsequently, the X-ray beam approaches the droplet edge, probing of the late evaporation and structure formation stages with the X-ray beam. The vertical dashed line indicates the initial X-ray beam position. b) From left to right, the GISAXS pattern prior to droplet deposition, at the drying stage at $t=38.9$ s and, the dried film at the same position. The $q_y$,$q_z$ coordinate system is indicated together with a scale bar. The horizontal dashed line indicates the sample horizon and the red cross indicates the direct beam. Both specular and direct beam are shadowed by circular beam stops. SB denotes the position of the specular peak. The red rectangle indicates the region of interest for the vertical cut. c) P1 and P2 indicate characteristic peaks of the formed lipid film. Vertical cuts for the -15.6s until 72.6 s ($t=0$ s denotes the droplet deposition, i.e. 7th GISAXS images or 7th curve from the bottom). The two characteristic peaks P1 and P2 are marked. Vertical cuts for the same positions are probed in the drying stage (left) and in the fully dried state (right). d) Intensity of peak P2 as a function of time obtained from a Lorentzian fit of the peak in panel c, during the residual solvent evaporation stage. The solid lines indicates intensity $\propto$ time growth law.}
    \label{gisaxs}
\end{figure}

We used \textit{in-situ} Grazing Incidence Small Angle X-ray Scattering (GISAXS)~\cite{baca2006cell,doshi2003peering,roth2011situ} to probe the nanostructure formation during droplet evaporation of 5.5 mM lipid solvent on the functionalized glass substrate (coated with PLL-g-PEG). Since chloroform as a halogenated solvent is prone to X-ray radical formation, the beam was positioned outside the droplet deposition area in order to avoid beam damage (Figure~\ref{gisaxs}a). After starting the sample scanning, the droplet was deposited with a fully automated pumping system (Figure S2). The onset of the solvent evaporation is fast, typically in the second regime, meaning that the solvent on the surface evaporates before the X-ray beam approaches the rim of the droplet (Figure~\ref{gisaxs}a). This in addition avoids beam damage in the liquid phase. The scan range is 8 mm with a step size of 0.1 mm, covering from mm gap outside the droplet position to inner part of the droplet. The acquisition time of each GISAXS image is 0.1 s. The complete evaporation is on the order of 1 min, so that the X-ray beam probes the residual solvent evaporation induced nanostructure formation. The scan is repeated twice with the second scan during the fully dried stage. Due to the drying of the droplet, the scanning (needed to avoid radiation damage via potential radical formation) leads to a space-time correlation. That implies that different positions of the X-ray beam probe the nanostructure at different times.

The GISAXS results show an initially featureless pattern of the glass substrate (Figure~\ref{gisaxs}b). The film after droplet deposition in the residual solvent evaporation phase shows a first peak P1 at $q_z  = 1.11~nm^{-1}$, corresponding to 5.66 nm real space distance. This first peak P1 is already established when the X-ray beam reaches the rim of the droplet ($t= 18.2$s), but not
present in Figure~\ref{gisaxs}b (left) on the template, indicating a unique feature due to the droplet deposition. The rim of the droplet is indicated by the first strong appearance of P1~\cite{roth2007situ,roth2010spatially}. The changes in intensity in P1 indicate coffee ring effects on the order of $100~\mu m$. Its initial increase in intensity is due to the already established nanostructure and induced by fast solvent evaporation when the X-ray beam moves from the rim to the inner part of the droplet. The increase in intensity here is solely due to more deposited material in the inner part of the droplet compared to the rim.

In late stages, a second peak P2 around $q_z  = 1.45~nm^{-1}$ occurs; its intensity also increases, but much delayed with respect to P1. Hence, we attribute this second peak to nanostructure formation due to residual solvent evaporation as its intensity increases with time considerably situated away from the rim of the droplet. 
The peak P2 clearly has nearly doubled its intensity in the dried stage (Figure~\ref{gisaxs}c). This indicates the final layer formation well after residual droplet formation. This second peak stems from a well-ordered vertical structure or a thicker nanostructure, where the specular reflected beam serves as a secondary source and is scattered at this nanostructure~\cite{zhang2016manipulating}. The distance in $q_z$ to the specular beam is roughly double the distance of P1 to the specular peak. Thus, P2 indeed serves as key scattering feature for nanostructure formation during residual solvent evaporation. The intensity of P2 as a function of time grows nearly linearly in time (Figure~\ref{gisaxs}d). This linear growth indicates a 3D formation of nanoscale structures where their volume is growing linearly in time with ongoing solvent evaporation. We attribute this to agglomeration of structures of preformed size ($\approx$ 5.66 nm, a typical lipid bi-layer thickness), as the peak position P2 stays constant, and only its intensity increases with time.

\subsection*{Solutal Marangoni flow drives the growth of giant lipid assemblies}

\begin{figure}[h!]
    \centering
    \includegraphics[width=\linewidth]{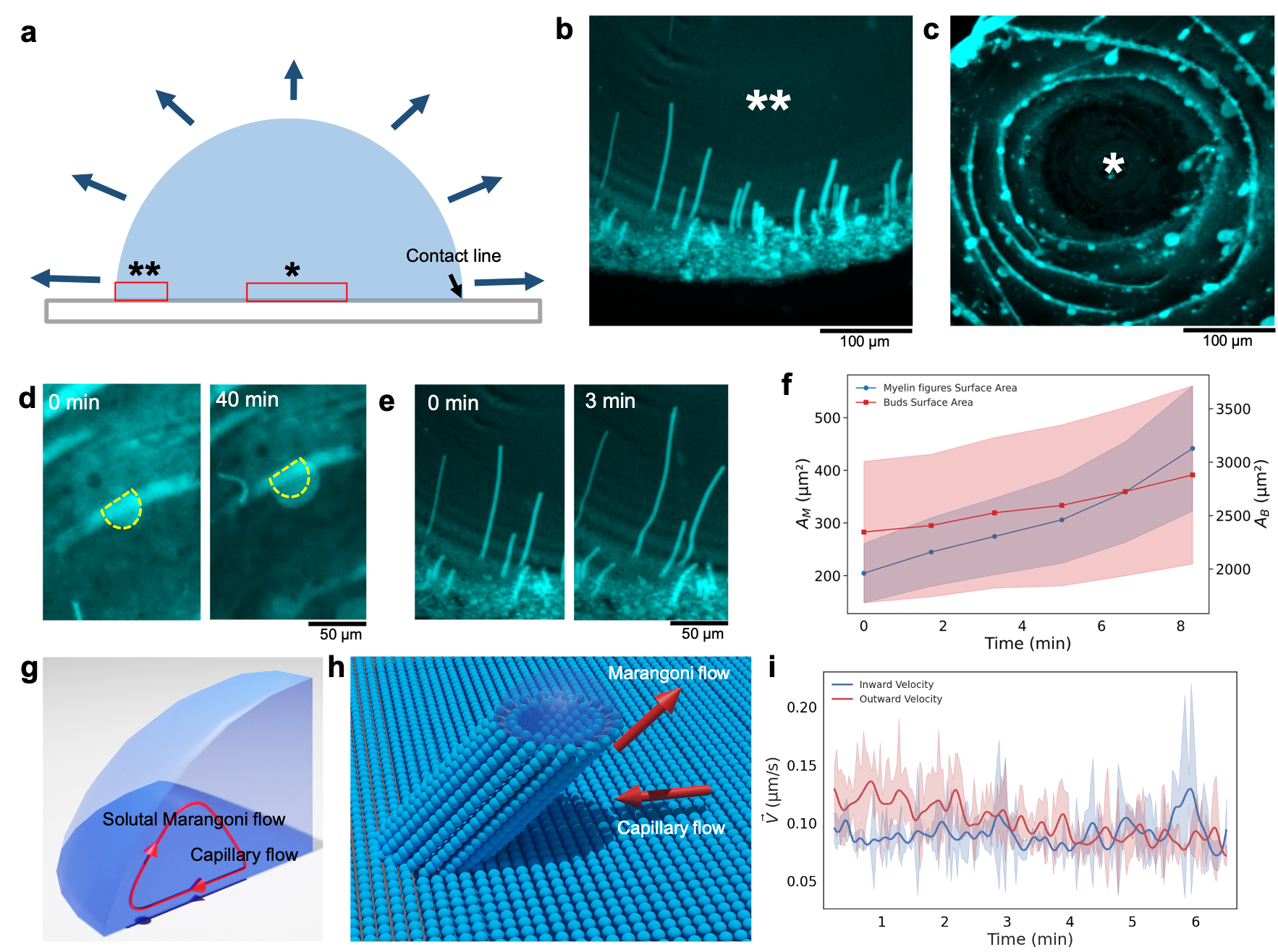}
    \caption{Formation of lipid assemblies from the lipid film as the result of solutal Marangoni flow inside the hydration droplet. a) Schematics of the hydration droplet, highlighting the central area (*) and periphery (**) of the droplet. b, c) Fluorescence microscope images of tubule formation at the periphery of the lipid film, along with lipid buds in the central part of the hydration droplet. d) Growth of the lipid buds in size over time. e) Growth of the myelin figures (tubule shape) in length over time. f) Measurements of the surface area of tubules and the lipid buds growing over time. g) Schematic representation of capillary and solutal Marangoni flow inside the evaporating sessile droplet. h) Schematic representation of the mechanism of lipid tubule growth due to the presence of an inward Marangoni flow. i) Velocity values of the inward (Marangoni) and outward (capillary) flows inside the hydration droplet.}
    \label{Fig3}
\end{figure}

After the lipid film had formed on the substrate, we hydrated it in two different manners: (i) by placing a hydration sessile droplet on the lipid film (Figure~ \ref{Fig1}e,\ref{Fig3}a) and (ii) by hydrating the lipid film in a microfluidic well (Figure S3). The lipid film was hydrated using a 0.2 M sucrose solution in both cases. Sucrose provides a defined osmolarity and is commonly used in lipid-vesicle preparation to control osmotic conditions ~\cite{chabanon2017pulsatile}. When the osmolarity of the surrounding medium is matched to that of the vesicle interior, abrupt osmotic imbalances can be avoided. In the present system, the initial hydration of the dry lipid film involves water uptake and swelling of the multilamellar structures. Additionally, in aforementioned cases, the hydration buffer was exposed to the ambient air and underwent evaporation, while the subsequent effects of evaporation on the hydration conditions are considered separately.

In the case of hydration as a sessile droplet, two different forms of lipid assemblies were observed: (i) lipid buds and (ii) myelin figures with a large aspect ratio (Figure~\ref{Fig3}b-e). Myelin figures consist of densely packed lipid assemblies, mainly coaxial cylindrical lipid bilayers~\cite{santangelo2002coiling,sakurai1984growth,sakurai1989cross}. Long myelin figures grew close to the contact line of the hydrating droplet, while small buds formed in the centre of the droplet. It should be noted that the hydration droplet on the lipid film was positioned so as to cover a slightly larger area than the lipid film to ensure complete hydration (Figure~\ref{Fig1}e,f). The formation of myelin figures initiates as semi-spherical buds appear from the periphery of the phospholipid film on the substrate, which continue to elongate and eventually develop into long tubular structures.  In most cases, these tubules remain in contact with the substrate and grow in size as they feed on the lipid film (Figure~\ref{Fig3}e). However, some of the tubules that detach from the lipid film show a reconfigurable shape (spherical) and migrate under the influence of internal flows of the hydration droplet. Moreover, both the lipid tubules and the lipid buds grow in size over time (measured by the projected surface area of the bud, Figure~\ref{Fig3}d-f).

We assume that in our experimental setup, hydration of dried lipid films can also lead to the spreading of a thin lipid bilayer along the substrate, often referred to as a prewetting layer or bilayer foot~\cite{radler1995phenomenology,Reiter1992}. Such a layer could modify lipid–substrate and lipid–water interactions, which can potentially facilitate lipid redistribution during the formation of myelin figures. However, our microscopy measurement does not resolve structures at the nanometer scale and therefore cannot establish the presence or absence of such a layer in our system. The potential role of this layer in lipid assembly formation requires further investigation, which is beyond the scope of the present study.

The growth of the lipid assemblies towards the center of the droplet suggests the presence of an inward flow, as an opposite flow to the capillary one. When a lipid film is hydrated by a droplet (usually in a few $\mu l$ volumes), the hydration droplet gradually evaporates. As evaporation of the hydration buffer progresses, the local solute (sucrose) concentration near the contact line increases, generating a solute gradient along the droplet~\cite{gelderblom2022evaporation}.
This can induce a net inward flow of water molecules toward the droplet center to balance the surface tension, known as solutal Marangoni flow (Figure~\ref{Fig3}g)~\cite{karpitschka2017marangoni,farhadi2022marangoni}. Therefore, the Marangoni flow starts to pull previously formed myelin figures from a bud shape to a tubule form (Figure~\ref{Fig3}h). For this reason, the myelin figures grow towards the droplet center along  the direction of Marangoni flow (Video S1). As a result, the hydration droplet exerts local hydrodynamic flows on the lipid film, which can then pull the lipid bilayers and lead to the formation of the observed long tubular assemblies.

To verify the presence of the inward Marangoni flow, we used fluorescent beads as tracers to visualize the presence of the Marangoni flows in the hydration droplet (Figure S4, Video S2). The velocity values of both inward flow (solutal Marangoni flow) and the outward flow (capillary flow) were measured using the particle tracking velocimetry method (PTV)~\cite{Maas1993}. The velocity values confirm the presence of a relatively strong inward flow, average values of $\sim$ 0.1 $\mu m/s$ (Figure~\ref{Fig3}i). The outward capillary flow also shows a similar value and trend, which then results in the formation of the Marangoni vortex (Figure~\ref{Fig3}g)~\cite{karpitschka2017marangoni,farhadi2022marangoni}. The presence of the inward flow confirms and underscores the mechanism of the pulling of the lipid assemblies by the inward flow and indicates the exertion of forces on the lipid buds to form them into tubules.

In addition to the sessile droplet, we hydrated the lipid film in a cylindrical well (hydration buffer with sucrose), in which the lipid film was immersed in a well (Figure S2). In this experimental setup, we did not observe formation of the myelin figures as long as the lipid film was immersed in the hydration volume. However, when the volume had almost evaporated, the formation of myelin figures was observed. We discuss that evaporation toward the walls initiates a Marangoni flow at the liquid front, which then leads to the formation of myelin figures. Hence,  this control experiment suggests that when the liquid interface is adjacent to the lipid bilayers, where the Marangoni flow is stronger, the resulting flow can exert sufficient forces to pull the lipid bilayers and eventually transform them into long tubular shapes.

Finally, to evaluate whether the specific inclusion of the anionic lipid DOPS influences the observed structural pathways, we performed control experiments using pure zwitterionic POPC lipid films in the complete absence of DOPS. The hydration of pure POPC under identical conditions yields the same characteristic spatial organization, with bud-like structures developing in the central region and myelin figures growing from the periphery (Figure S5). This demonstrates that the observed morphological development is robust against lipid composition variations and is not conditioned on the presence of anionic lipids, confirming that physical hydration dynamics and hydrodynamic forces predominantly govern structure formation.

\subsection*{Estimation of Marangoni shear stress on the lipid film}

We conducted a series of additional experiments to confirm the role of Marangoni flow in the formation of myelin figures by excluding or modifying the solute (sucrose) in the hydration droplet. In the case of pure water as a hydration buffer in a sessile droplet form, no formation of myelin figures was observed (Figure S6). This result indicates that the presence of sucrose contributes to the formation of a solutal Marangoni flow, a favorable condition for the formation of myelin figures. Nevertheless, it should be noted that the sucrose-containing hydration medium establishes an osmotic pressure difference that facilitates the hydration of the lipid bilayers and ultimately their detachment from the lipid film. 

In a further experiment, we tested polyethylene glycol (PEG), a well-known polymer that results in the emergence of solutal Marangoni flow inside evaporating sessile droplets. Two different concentrations of PEG, namely 1\% and 3\% weight/weight ratio (w/w), were used. We have observed that myelin figures form and grow close to the droplet contact line, similar to the sucrose case. To compare these cases, we calculated the osmotic pressure and Marangoni numbers of the solutions. Osmotic pressure (\( \Pi \)) was calculated using the van't Hoff equation~\cite{van1887function},
$\Pi = iCRT$, 
where $i$ is the van't Hoff factor (for non-electrolytes \( i = 1 \)), \( C \) is molar concentration (mol/l), \( R \) is the ideal gas constant, and \( T \) is absolute temperature ($^\circ$K), considered as room temperature 25 $^\circ$C. In addition, we calculated the solutal Marangoni number of the hydration solutions with the following equation~\cite{chen2017marangoni}; 
\begin{equation}
\text{$Ma_s$} = |\partial \gamma / \partial c|\frac{\Delta c \cdot R}{\mu D}
\end{equation}

where $\partial \gamma / \partial c \ $ refers to the change in surface tension with respect to concentration in the hydration buffer, $\Delta c\ $ is the concentration difference across the interface, $R$ is the droplet radius, $\mu$ is the dynamic viscosity, and $D$
is the diffusion coefficient of the solute (see Supporting Information). The osmotic pressure and solutal Marangoni numbers are significant in all the cases of sucrose and PEG concentrations (Table S1). Compared to pure water, this indicates the role of Marangoni flow and osmotic pressure in the formation of lipid assemblies. Considering that the Marangoni number for pure water is 0, the experiments highlight that the Marangoni flow plays a key role in the formation of lipid assemblies inside the hydration droplet.

\begin{figure}[h!]
    \centering
    \includegraphics[width=\linewidth]{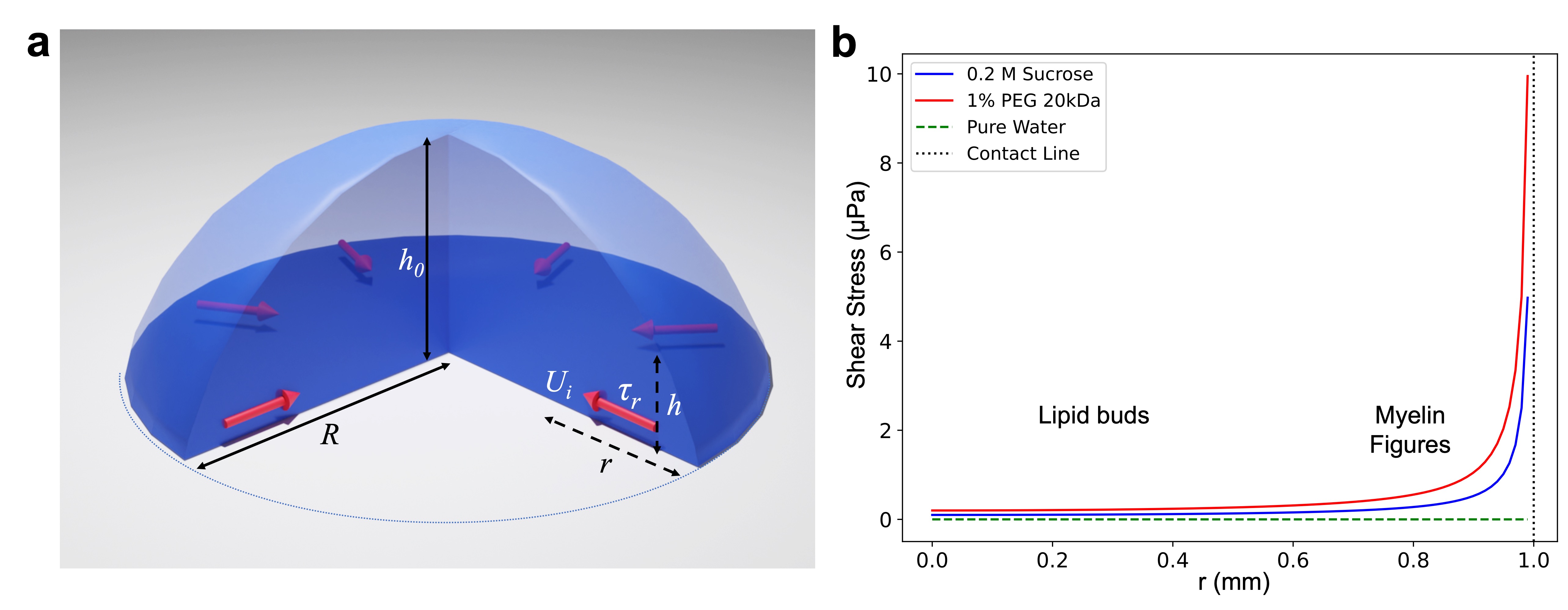}
    \caption{Shear stress as the result of inward Marangoni flow inside the hydration droplet. a) 
    Schematics of the droplet highlighting the inward flow and the resulting shear on the lipid film ($\tau_r$). The red arrows represent shear forces as the result of Marangoni flow. b) The graph showing the scale of shear forces applied on the lipid film along the radius of the droplet (the rim of the droplet is situated at $R=1~mm$), showing higher values close to the contact line of the droplet where the myelin figures were observed in the experiments.}
    \label{graph}
\end{figure}

Although the solutal Marangoni flow appears as the main hydrodynamic force for pulling the lipid buds, the flow eventually causes a shear stress on the substrate on which the lipid film has been deposited. The shear stress is applied in the direction of the inward flow towards the droplet centre (Figure~\ref{graph}a). We calculated the shear stress applied on the lipid film to understand the magnitude of forces being applied on the lipid film. In this regard, we use the measured inward velocity values ($U_i$) to calculate the shear stress ($\tau_r$) on the substrate. We assumed a non-slip surface as a boundary condition~\cite{muller2005lubrication,ramakrishna2013adhesion} and considered the cap shape of the hydration droplet. Hence, $\tau_r$ can be calculated as ~\cite{oron1997long,snoeijer2013moving}(see full description in supporting information): 

\begin{equation}
\tau_r = \frac{\mu U_i}{h_0 (1-(\frac{r}{R})^2)}
\end{equation}

The $U_i$ was taken from the particle imaging measurements, with an average value of 0.1 $\mu m/s$. The pure water was considered as a comparison, which was also seen in experiments to not apply any shear forces. The results show that it $\tau_r$ is considerably high close to the contact line of the droplet, where the lipid tubules were observed in the experiments. The shear forces are in $\mu Pa$ range (Figure~\ref{graph}b), which is sufficient to pull the lipid buds and form them into tubule shapes~\cite{lor2016simple}. This signifies that, due to the shape of the evaporating sessile droplet, the addition of a small amount of solute can lead to sufficient Marangoni stress on the lipid film to form long myelin figures.

\subsection*{Drying-induced retraction of myelin figures}

\begin{figure}[h!]
    \centering
    \includegraphics[width=0.85\linewidth]{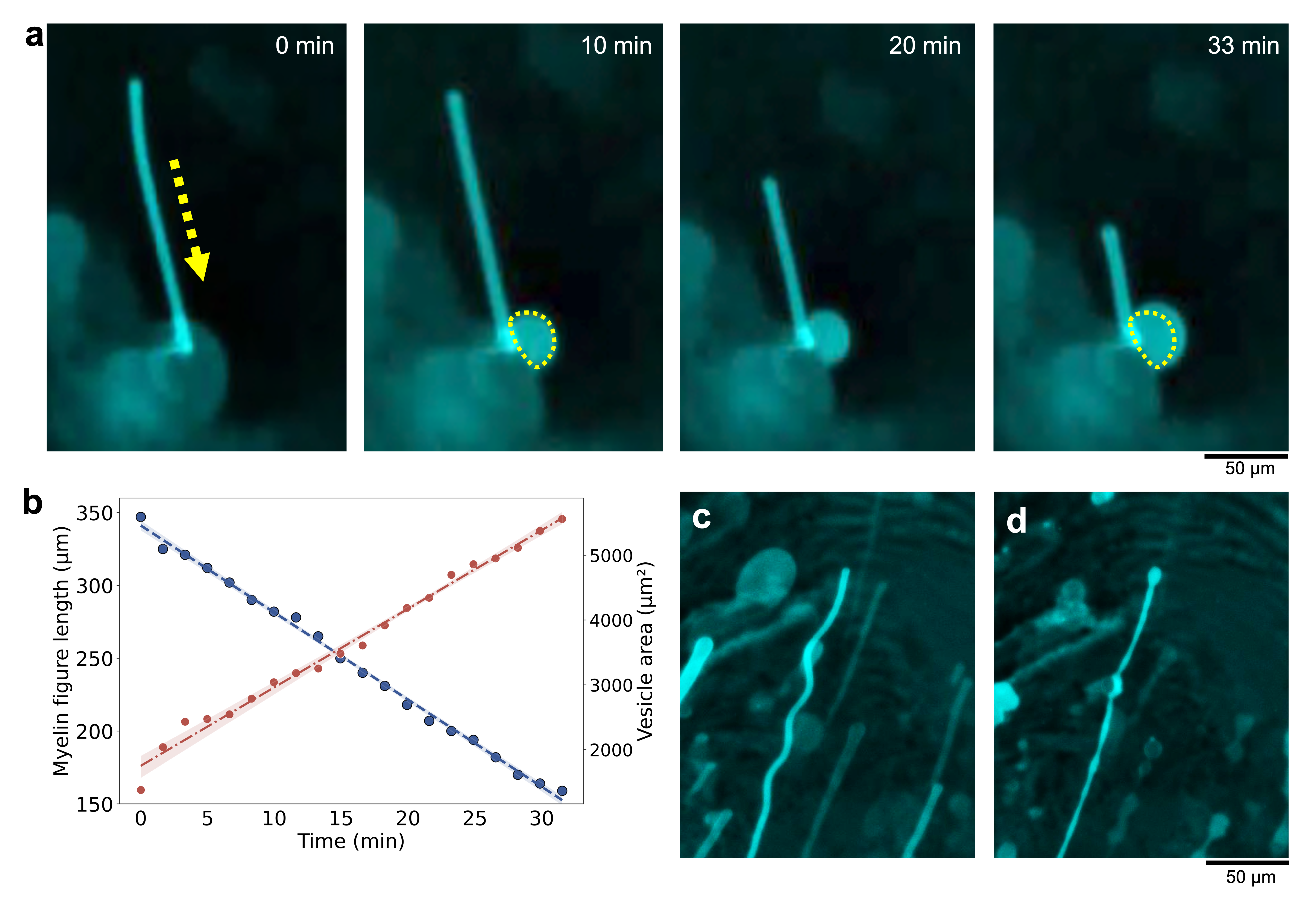}
    \caption{Reversal dynamics in the lipid tubules due to the drying out of the hydration droplet. a) Time-lapse images of the lipid tubule retracting as a result of the drying out of the hydration droplet. b) Graph showing the decrease in length of the lipid tubule and the increase in the surface area of the basal lipid bud. c) Wrinkling instability observed in the long lipid tubules during drying out. d) Extreme deformation of the lipid tubules shortly before complete drying.}
    \label{Fig5}
\end{figure}

When the hydration droplet begins to dry out, a reversal of the formation of lipid tubules to lipid buds is observed. Drying out here refers to the complete evaporation of the hydration droplet, as it slowly evaporates in the ambient conditions. When the volume of the hydration droplet is greatly reduced, the length of the tubules decreases, and the growth of the lipid bud is observed at the base of the lipid tubules, where they connect to the lipid film (Figure~\ref{Fig5}a, Video 3). The reduction in the length of the tubule and the increase of the surface area of the basal bud have linear trends (Figure~\ref{Fig5}b). In addition, the myelin figures became highly wrinkled in relatively long tubules and exhibit regular wave-like instability (Figure~\ref{Fig5}c,d). Nevertheless, these observations are made shortly before the hydration droplet dries out completely; after complete dehydration, the lipid tubules vanishes entirely. 

The retraction or shrinkage of the lipid tubules into the lipid reservoir upon drying out of the hydration droplet can be understood as a consequence of the thermodynamic response of lipid arrangements to dehydration. We assume that the extended myelin figures morphology is maintained by two driving mechanisms, the hydrodynamic Marangoni flow and the hydration-gradient stress. Hydration gradients across lamellar lipid structures are known to generate stresses that drive lipid redistribution and growth of myelin figures~\cite{zou2006stability,zou2009myelin,tayebi2012long}. Our experimental observations then indicate that such structures are dynamically maintained rather than being stable structures at local equilibrium and that they stop growing and retract once the solutal Marangoni is removed. The transient nature of these structures is also consistent with studies of hydration-induced myelin structures, which showed that tubular lipid assemblies form and grow in the presence of a driving stress and retract when this stress is removed~\cite{zou2006stability,zou2009myelin,huang2005confined}. 

Under Marangoni flow, on the other hand, a mechanical force persists as long as the flow is in action. In our system, the Marangoni flow therefore provides an additional hydrodynamic driving force besides the hydration-gradient stress that can promote lipid redistribution and sustain the extended myelin figures morphology during rehydration and evaporation.
In the later stages of the evaporation, when the droplet is close to drying out, Marangoni flow is no longer effective. At the same time, the hydration gradient across the lipid–water interface progressively decreases as the water content of the droplet is depleted, thereby reducing the associated hydration-gradient stress. With both driving mechanisms ceasing, and with the increased membrane rigidity caused by dehydration, the lipid tubules vanishes entirely. Dehydration leads to increased bending stiffness and reduced flexibility of the membrane~\cite{chen2001instability}, resulting in collapse or retraction of the tubular structures that were previously stabilized by the Marangoni flow and hydration-gradient stress. In addition, evaporation can lead to osmotic imbalances across the lipid–water interface that generate pressure forces that further destabilize the extended tubule structure and promote a return to the energetically favorable, condensed lipid pool~\cite{meleard2011advantages,marsh1996lateral}. This transition leads to reduced membrane flexibility and can cause the tubules to shrink or take on wavy, unstable shapes.

These observations highlight the importance of maintaining a stable hydration environment for the persistence of the lipid assemblies inside the hydration droplet. We suggest that evaporation can be controlled to form the lipid assemblies by carefully tuning the evaporation dynamics, such as vapor pressure and temperature. In this way, the hydration droplet approach could offer a trivial method for producing vesicles or other lipid-based compartments without the need for complex instrumentation, leveraging natural physicochemical gradients. Moreover, it may be possible to exploit the transient Marangoni-driven myelin figure formation for switchable assembly of lipid structures. However, this work focuses more on revealing insights into the dynamics and potential of the evaporation-hydration cycle in the form of a sessile droplet, and it is adaptable to further improvements.

\subsection*{Variation in the size and morphology of lipid vesicles}

\begin{figure}[h!]
    \centering
    \includegraphics[width=\linewidth]{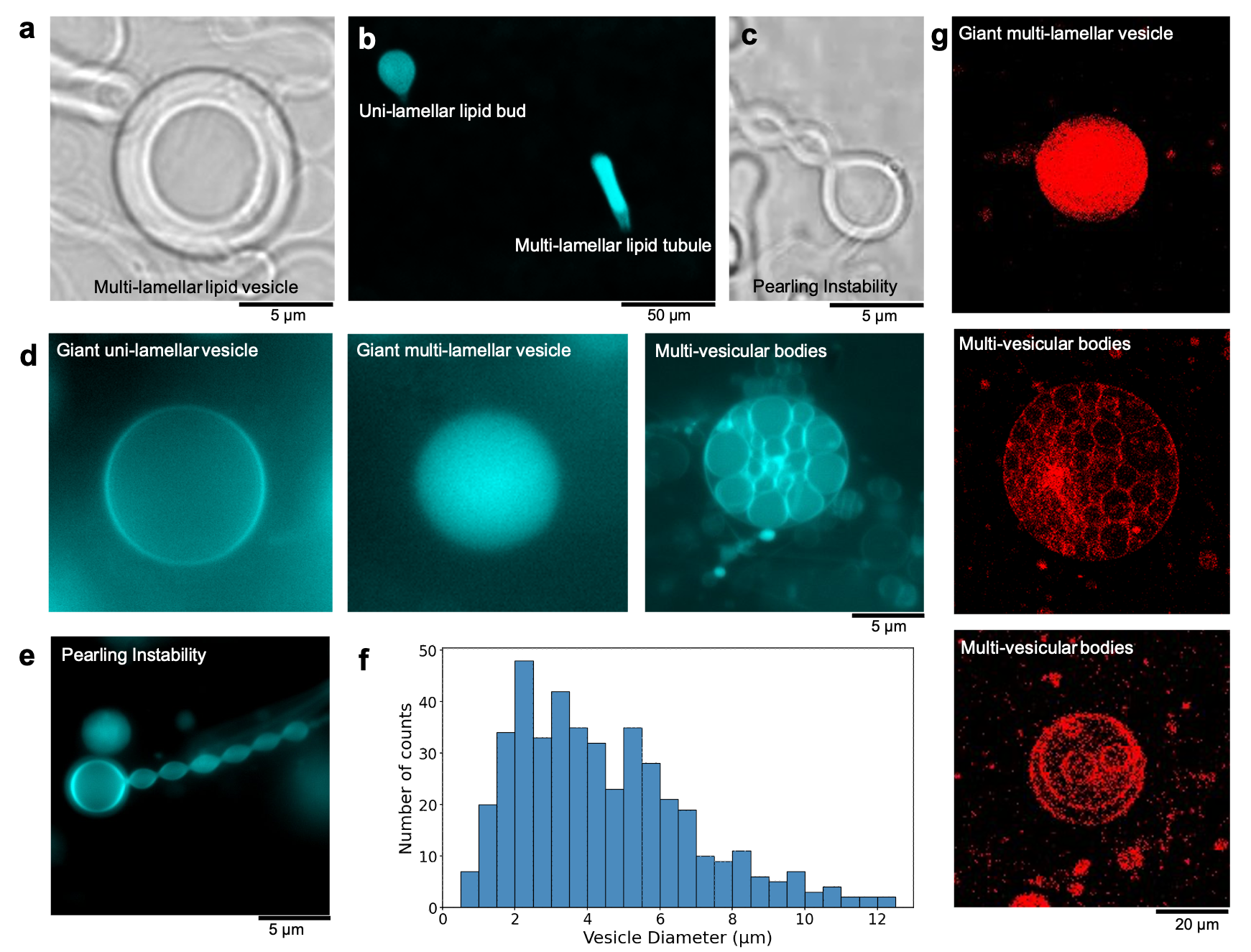}
    \caption{Giant vesicle assemblies formed inside the hydrating sessile droplet obtained from a hydrated with 0.2M sucrose solution. a) Phase contrast microscopy image of a multi-lamellar lipid vesicle. b) Fluorescence microscopy images of a uni-lamellar lipid bud and a multi-lamellar lipid tubule inside the hydration droplet. c) Example of pearling instability inside the hydration droplet, as an instability form that occurs in lipid tubules experiencing strong shear forces. d) Examples of the collected lipid assemblies from the hydration droplet, showing a wide range of shapes. e) An example of a free-standing lipid tubule with pearling instability. f) Measurements of the size distribution of the collected vesicles. g) Confocal images of the lipid structures confirming similar structures seen in panel (d).}
    \label{Fig6}
\end{figure}

The lipid assemblies formed inside the hydration droplet show a wide range of sizes and shapes. Both phase contrast and fluorescent microscopy images show the formation of single-layer and multilayer lipid assemblies, regardless of their shapes. In fluorescent images, the multilayer assemblies are seen as high intensity of the fluorescent signal; however, in the phase contrast microscopy images, the layers are distinguishable (Figure~\ref{Fig6}a,b). In addition to the formation of multi-lamellar vesicles, pearling instability~\cite{bar1997critical,campelo2007model} was also observed to form under the Marangoni stress (Figure~\ref{Fig6}c). Formation of multi-lamellar lipid assemblies were more visible where lipid film was more intense and stronger Marangoni flow was present. In the centre of the droplets, however, the lipid assemblies were mostly uni-lamellar.

In the droplet setup, the myelin figures or buds tend to stick to the lipid film. Those that detach from the film maintain their original shape under the flow or approach a vesicle shape to minimize energy. However, due to the constant movement of the lipid assemblies, it was difficult to observe them over a longer period of time. We therefore collected them so that we could examine them more closely under a microscope. After hydrating the lipid film, the resulting lipid assemblies were collected (see Methods).   
Without any mechanical processing, the collected samples were enclosed between two glass slides and imaged~\cite{nasirimarekani2024flat}.

Upon collection of the lipid vesicles, a wide range of vesicle sizes and shapes were observed (Figure~\ref{Fig6}d-f). Although many individual vesicles were observed, complex aggregates such as clusters of many vesicles in a single vesicle, multi-vesicular bodies, and free-standing lipid tubules with pearling instability were observed in the collected samples (Figure~\ref{Fig6}e). These vesicular structures were also observed in the corresponding confocal fluorescence images, which showed similar overall morphologies and spatial organization (Figure~\ref{Fig6}g). It is more likely that multi-lamellar lipid arrangements form in the periphery of the lipid film (coffee ring pattern). However, We assume that multilayered lipid stacks that are pulled by the inward flow lead to the formation of multi-lamellar lipid assemblies.

\section*{Conclusions}

Here, we present experimental work demonstrating how a single evaporation-hydration cycle leads to the spontaneous formation of lipid assemblies in a sessile droplet. We show that the evaporation of a microliter-scale droplet can self-assemble lipid molecules at the droplet interface into lipid bilayer films. Subsequent hydration of this resulting film, combined with hydrodynamic forces, drives the formation of lipid structures inside the droplet. We confirm that the internal Marangoni flow exerts sufficient force to lift the lipid bilayers and form them into long lipid tubules pointing toward the center of the droplet. Because standard hydration alone does not necessarily lead to these assemblies, the evaporation of the hydration droplet acts as the critical driver, generating the surface tension gradient required to induce Marangoni flow. Our work thus shows how a microscale evaporation process leads to the direct formation of lipid assemblies. Furthermore, this study highlights the potential role of evaporation-hydration cycles in lipid vesicle formation relevant to protocell models. Consequently, we foresee potential applications in droplet microfluidics, where utilizing remarkably small volumes serves as a key advantage.

\section*{Experimental Section}

\subsection*{Materials}

1,2--dioleoyl--sn--glycero--3--phospho--L--serine
(sodium salt) (DOPS) in chloroform, 10 mg/mL, MW 810.03, was purchased from Avanti Polar Lipids. 16:0-18:1 PC, containing chloroform and 1-palmitoyl-2-oleoyl-sn-glycero-3-phosphocholine (POPC), 50 mg/mL, MW 760.076, was purchased from Avanti Polar Lipids. Texas Red™ 1,2--Dihexadecanoyl--sn-Glycerin--3--Phosphoethanolamin, Triethylammoniumsalz (Texas Red™ DHPE), 1 mg, MW 1381.85, 583/601 nm, was purchased from ThermoFisher Scientific. Chloroform was purchased from Honeywell. MQ water was used to prepare all buffer solutions. Sucrose was purchased from Sigma-Aldrich.

Poly(L-lysine)-graft-poly(ethylene glycol) (PLL-g-PEG) (SuSoS377 AG, Switzerland) was used for surface functionalization at a final concentration of 0.1 mg/mL in 10 mM 4-(2-378 hydroxyethyl)-1-piperazineethanesulfonic acid (HEPES) buffer (pH 7.4, room temperature). High-resolution glass slides (24 × 55 mm) were sourced from Paul Marienfeld GmbH \& Co. KG 381, Germany.

\subsection*{Sample preparation}
For lipid solutions: A lipid stock solution was prepared at 54.55 mM (v/v), with a volume composition of 79.2\% POPC in chloroform, 19.8\% DOPS in chloroform, and 1\% TR-DHPE in chloroform. A second solution was made by diluting the lipid stock solution (without TR-DHPE) tenfold in chloroform to a final volume composition of 5.55 mM (v/v), while maintaining the 1\% TR-DHPE concentration in the final solution. The samples were thoroughly vortexed before use.

For Buffer solutions:
0.2 M sucrose buffer (w/v) was prepared by adding 6.846 g of sucrose (342.30 g/mol) to 500 mL of MQ water. The sample was left on a magnetic stirrer for 3 hours until sucrose was completely dissolved. Similarly, for 1 and 3 \% PEG, the dry weight of PEG (20k) was measured and dissolved in 0.2 M sucrose buffer solution. The solution was left on a magnetic stirrer for 3 hours, until completely dissolved.

\subsection*{Experimental setup}
A lipid solution of 0.2 - 1 $\mu$L was either deposited onto the polymer-brushed glass or a normal glass surface. The lipid film was achieved by drying the droplet at room temperature. Due to the very low sample volume and volatile nature of the carrying solvent, i.e., chloroform, it evaporates in 2 - 10 seconds (depending on the volume). Hence, the procedure eliminates the long waiting period typically required for drying similar bulk solutions. Therefore, allowing it to be used immediately or after a certain time, as required.

The substrate with the dried lipid pattern was then placed on the microscope stage inside a climate chamber for further processing. The lipid film was subsequently hydrated with 0.3 to 1 $\mu$L droplets of the relevant buffer solution, and images were recorded until dried. A series of hydration and rehydration cycles was provided as mentioned earlier. The humidity inside the chamber was continuously monitored for humidity-dependent experiments.

For microfluidic studies, the lipid solution was deposited similarly inside a 3.5 mm wide polymer-brushed PDMS well (height 2.5 mm). The well was then gently filled with 5 $\mu$L of the buffer without disturbing the dried lipid film. Subsequent confinement and unconfinement were done by covering or removing a translucent adhesive from the surface of  the well.

\subsection*{PLL-g-PEG Surface Functionalization}
The process of applying a PLL-g-PEG coating to glass substrates consists of two main steps:
\subsubsection*{(i) Cleaning}
Glass cover slips were initially immersed in 100\% ethanol for 10 minutes, followed by thorough rinsing with deionized water. They were then sonicated in an acetone bath for 15 minutes, after which they underwent a 10-minute incubation in 96\% ethanol. To ensure the removal of contaminants, the coverslips were further incubated in a 2\% Hellmanex III solution for 2 hours. Finally, they were extensively rinsed with deionized water to eliminate any remaining Hellmanex III and were dried using filtered pressurized air.  
\subsubsection*{(ii) Surface Functionalization}
Following the cleaning process, the glass slides were subjected to air plasma treatment for 3 minutes at 0.5 mbar to activate the surface. They were then incubated in a 0.1 mg/mL solution of poly(L-lysine)-graft-poly(ethylene glycol) (PLL-g-PEG) (SuSoS AG, Switzerland) prepared in 10 mM HEPES buffer (pH 7.4). The incubation was carried out for 30 minutes on parafilm (Pechiney, U.S.A.) inside a ventilated hood. After incubation, the slides were carefully retrieved, and any residual PLL-g-PEG solution was removed by air drying. All steps were performed at room temperature to maintain consistency in surface functionalization.

\subsection*{Surface Profilometry and Height Analysis}
To quantify the height distribution of the dried lipid patterns on the surface, surface profilometry was performed using a 3D laser scanning microscope (VK-X200, Keyence). Imaging was executed using a 408~nm violet laser light source in combination with a 10$\times$ objective lens. For each sample, 3D topographical height maps were recorded by optical z-stacking. Cross-sectional line profiles were subsequently extracted using the Keyence VK Analyzer software. Profile lines were scanned from the outer boundary of the dried lipid deposition pattern toward the central region to determine the rim peak heights and internal height variations.

\subsection*{Microfluidic Well Fabrication}
Microfluidic wells were fabricated by mixing polydimethylsiloxane (PDMS) with a curing agent in a 9:1 ratio using the SYLGARD\textsuperscript{TM} 184 Silicone Elastomer Kit (Dow Inc.). The mixture was degassed in a vacuum oven to remove air bubbles before pouring onto a glass substrate. The mold was then cured at 75~\textdegree C for 2 hours in a vacuum oven. After complete curing, the PDMS layer was carefully peeled off, and wells with a height of 2.5 mm and a diameter of 3.5 mm were punched.
Next, both the PDMS wells and the cleaned glass slide (cleaning procedure in the previous section) were subjected to oxygen plasma treatment for 3 minutes to activate their surfaces and enhance adhesion. Irreversible bonding was achieved by bringing the activated surfaces into direct contact without the need for post-baking. For surface functionalization, the PDMS wells were partially filled with a PLL-g-PEG and HEPES solution and gently dried, following the previously described procedure.

\subsection*{Microscopy}
The imaging was performed using 2 inverted microscopes, including a Delta Vision-Olympus IX-71 and the Spinning Disc Microscope Olympus IX83, Japan. Various objective lenses, including 4X, 10X, 20X, 40X, and 60X (Olympus, Japan), were employed based on the experimental configurations. In Delta Vision, the excitation of the samples was performed with a Lumen 200 metal arc lamp (Prior Scientific Instruments, U.S.A.). High-resolution images were captured with a CoolSnap HQ2 CCD camera (Photo-metrics) at a varying frame rate. In the Spinning Disc microscope, bright field images were taken using IXon Ultra EMCCD dual camera setup and SD-Unit CSU-X1, Yokogawa, Japan at different frame/rates. Confocal laser scanning microscopy (CLSM) was performed using an LSM 880 microscope (Carl Zeiss, Germany). The lipid membranes labelled with 1 mol\% Texas Red–DHPE (TR-DHPE) were excited using a 561 nm laser, and fluorescence emission was collected over the wavelength range of 574–699 nm. The images were acquired with 40x objective to characterize the morphology of the collected vesicles

\subsection*{GISAXS Measurements}
The in situ GISAXS measurements were conducted at the P03 beamline of the PETRA III storage ring at DESY, Hamburg, Germany~\cite{buffet2012p03}. The X-rays, with an energy of 12 keV and a wavelength of 1.033 Å, were used with a beam size of 23 × 19 $\mu m^2$ (horizontal × vertical dimensions). For the measurements, an incident angle ($\alpha$) of 0.35° was selected. The scattered intensity from the sample was recorded using a PILATUS 2M detector (Dectris, Baden, Switzerland) with a pixel size of 172 × 172 $\mu m^2$, positioned at a distance of 7860 ± 1 mm from the sample. The two-dimensional scattering profiles were obtained by pixel-wise integration using the DPDAK software suite~\cite{benecke2014customizable}.

\subsection*{Automated Sessile Droplet Formation for GISAXS Measurements}

A custom sample holder was designed to hold a dispensing tube at a fixed distance of approximately 1 mm above a glass substrate. Lipid–chloroform solutions were prepared at the desired concentration prior to the experiment. Droplet formation was achieved using a syringe pump (Standard Infuse/Withdraw PHD 2000 Syringe Pump), which was operated set and initiated in the experimental hutch EH2 of P03 beamline during the in situ GISAXS experiment. The flow rate and total dispensed volume were adjusted to generate a stable sessile droplet on the glass substrate. To enable remote monitoring, a camera was installed inside the measurement chamber, providing real-time visual feedback of the pipetting process. The entire assembly, comprising the sample holder, syringe pump, and tubing, was mounted on the sample stage of the GISAXS instrument. Once the droplet was formed, GISAXS measurements were initiated without the need for direct access to the sample environment.

\subsection*{Vesicle Collection}
A 5 $\mu$L sample of the lipid stock solution (54.55 mM) was gently distributed into various droplet sizes for evaporation or alternatively spread as a thin film over a polymer-brushed glass surface. Following solvent evaporation, the lipid film was hydrated with 10–15 $\mu$L of 0.2 M sucrose solution under controlled hydration conditions. After one hour of hydration, the vesicles were carefully collected into an Eppendorf tube, followed by additional rinsing of the substrate with 0.2 M sucrose solution to collect any residual lipid vesicles. Without shaking, the collected sample was then left at room temperature for further examination. The growth of lipid vesicles was tracked as a function of time.  After 3 days, the sample was carefully pipetted and confined (h, 100 $\mu$m) between 2 polymer-brushed glass surfaces, and images were taken by using the Deltavision 60X objective.

\subsection*{Image Analysis}
Image quantification, such as image processing and vesicle counting  and measurements, was done by using ImageJ/Fiji. The graphs were plotted in Python.

\section*{Acknowledgements}
The authors acknowledge the financial funding provided by Boost fund program of Guidance, Skills\&Opportunities organization (GSO) and Max Planck Society funds. The authors acknowledge and thank technical support of Katharina Gunkel and Heydar Habibimarkani. Y.Z. and S.V.R. acknowledge
financial support from the Bundesministerium für Bildung und Forschung (now:
Bundesministerium für Forschung, Technologie und Raumfahrt (BFTR)) for funding in the
framework ErUM Data via grant number 13D22CH7 "Versatile Inverse Problem Framework".

\section*{Author contribution}
V.N. designed the research and conceived the funding. R.J conducted the experiments. Y.Z, V.B. S.K.V and S.V.R. conducted the \textit{in-situ} GISAXS measurements and analysis. All the authors discussed the results and assisted in the preparation of the manuscript.

\section*{Conflict of Interest}
The authors declare no conflict of interest.

\printbibliography
\clearpage
\setcounter{page}{1}
\providecommand{\theHpage}{}
\renewcommand{\theHpage}{supp.\arabic{page}}
\setcounter{figure}{0}
\renewcommand{\thefigure}{S\arabic{figure}} 
\renewcommand{\theHfigure}{suppfigure.\arabic{figure}} 

\begin{center}
{\Large \bfseries Supporting Information}

\vspace{0.4em}
{\large \bfseries Spontaneous Lipid Vesicle Formation Inside a Droplet Through an Evaporation–Hydration Cycle}

\vspace{0.5em}
Robab Jahangir$^{1,2}$, Yufeng Zhai$^{3}$, Vaishnav B$^{4}$, Sarathlal Koyiloth Vayalil$^{3,4}$, Stephan V. Roth$^{3,5}$, Vahid Nasirimarkani$^{1,2}$$^*$

\vspace{0.8em}
\small
\linespread{0.85}\selectfont
$^1$Max Planck Institute for Dynamics and Self-Organization, Am Fassberg 17, 37077, Göttingen, Germany\\
$^2$Laboratory of Fluid Physics, Pattern Formation and Bio-complexity, Am Fassberg 17, 37077, Göttingen, Germany\\
$^3$Deutsches Elektronen-Synchrotron DESY, Notkestr. 85, 22607, Hamburg, Germany\\
$^4$Applied Science Cluster, UPES, Dehradun, Uttarakhand, 248007, India\\
$^5$Department of Fibre and Polymer Technology, Division of Fibre Processes,
Teknikringen 56, SE-100 44 Stockholm, Sweden
\linespread{1}\selectfont

\vspace{1em}
\normalsize
Corresponding author: vahid.nasirimarekani@ds.mpg.de 

\vspace{1.6em}
\noindent
Number of pages: 11 \quad | \quad Number of figures: 6 \quad | \quad Number of tables: 2 \quad | \quad Number of videos: 3

\vspace{2.8em}
\textbf{Table of Contents}  
\end{center}

\noindent
1. Surface topography and height profilometry of the lipid deposit (Figure S1), p. 2\\
2. Automated sessile droplet formation for \textit{in-situ} GISAXS measurements (Figure S2), p. 3\\
3. Hydration of lipid film in a microfluidic well (Figure S3), p. 4\\
4. Inward and outward flows inside the hydration sessile droplet (Figure S4), p. 5\\
5. Hydration of Pure POPC Lipid Films (Figure S5), p. 6\\
6. In the absence of the Marangoni flow, no lipid assemblies form (Figure S6), p. 7\\
7. Calculation of the osmotic pressure and solutal Marangoni flow (Table S1–S2), p. 8\\
8. Shear Stress Due to Marangoni Flow in Sessile Droplets, p. 10\\

\newpage

\newpage 
\subsection*{Surface topography and height profilometry of the lipid deposit on clean glass slide}

\begin{figure}[h!]
    \centering
    \includegraphics[width=0.8\linewidth]{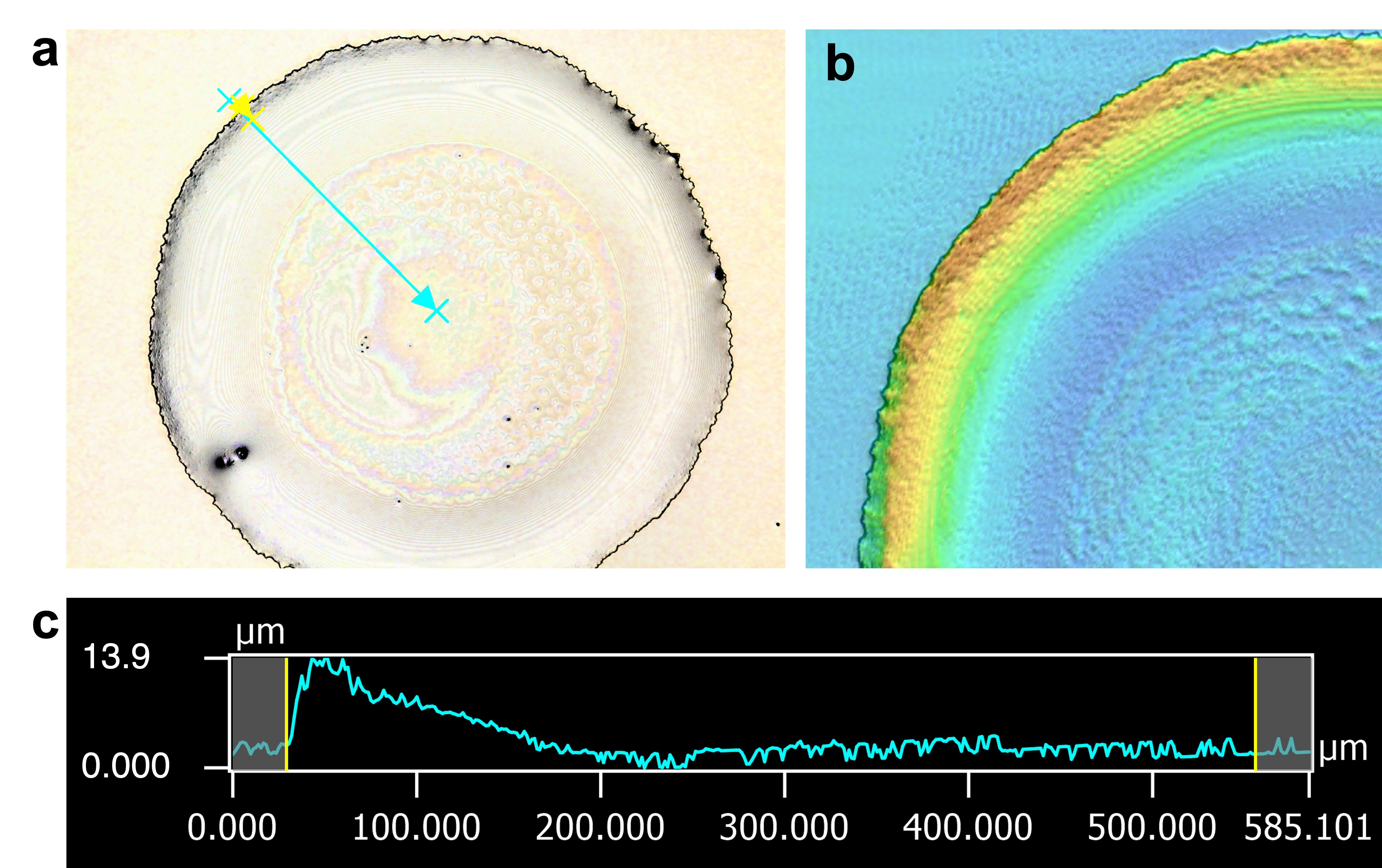}
    \caption{Surface topography and cross-sectional profile of the dried lipid deposit. a) Optical image of the dried droplet deposit, where the arrow indicates the radial line along which the height profile was measured. b) 3D surface topography map of the lipid deposition. c) Corresponding height profile along the radial trajectory in (a), showing the elevation and thickness distribution of the lipid deposit from the contact line toward the center.}
    \label{fig:enter-label}
\end{figure}

\newpage
\subsection*{Automated sessile droplet formation for GISAXS measurements}

The automated sessile droplet formation setup for \textit{in situ} GISAXS measurements consists of a custom sample holder designed to position a dispensing tube at a defined distance (approximately 0.5 mm) above a glass substrate. A syringe pump, controlled remotely from the GISAXS beamline control room, drives the injection of a lipid-chloroform solution. The pumping parameters, namely flow rate and total dispensed volume, are precisely adjusted to form a stable sessile droplet. A camera installed inside the measurement chamber provides real-time visual feedback of the pipetting process, enabling remote monitoring and alignment without entering the beamline enclosure during measurements.

\begin{figure}[h!]
    \centering
    \includegraphics[width=0.75\linewidth]{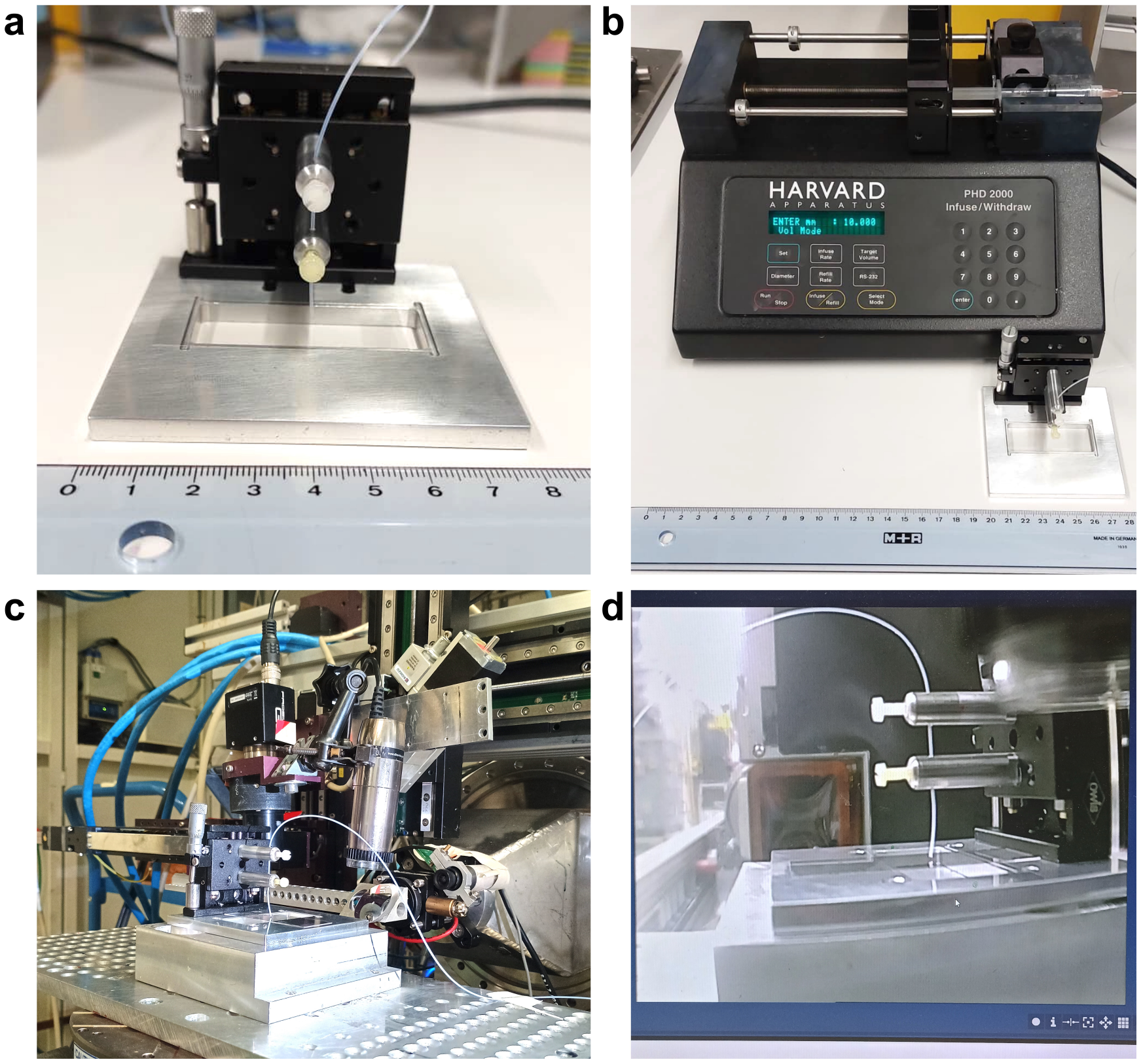}
    \caption{Experimental setup for automated sessile droplet formation. a) Photograph of the custom sample holder with the dispensing tube positioned above the glass substrate. b) The syringe pump used for automated formation of the droplet. c) Assembled sample holder mounted on the GISAXS measurement platform. d) Remote real-time observation of the automated pipetting process via the in-chamber camera.}
    \label{droplet-setup}
\end{figure}

\newpage
\subsection*{Hydration of lipid film in a microfluidic well}
\begin{figure}[h!]
    \centering
    \includegraphics[width=\linewidth]{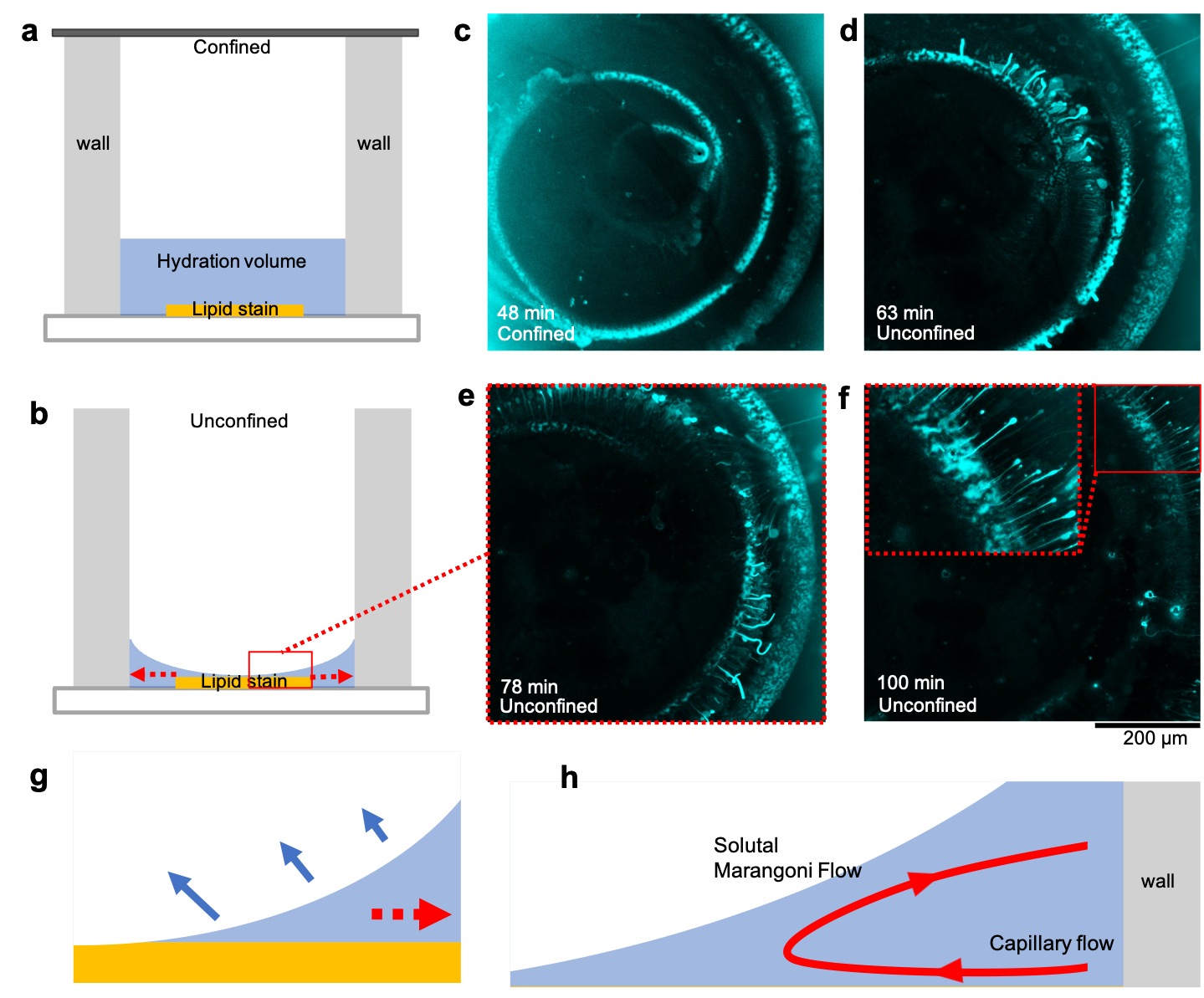}
    \caption{Hydration of lipid film in a microfluidic well. a) Schematic representation of the hydration of lipid film in the well. The well was covered to prevent evaporation. b) Evaporation of the hydration volume as a result of exposing the well. c) Microscopic images showing that no myelin figures are present in the case shown in panel a. d) Formation of myelin figures for the case shown in panel (b). e,f) Formation of myelin figures as the water interface progresses toward the walls. g,h) A schematic view of the receding liquid front showing the formation of the Marangoni flow as a flow directed toward the wall.}
    \label{Fig S2}
\end{figure}

\newpage
\subsection*{Inward and outward flows inside the hydration sessile droplet}

\begin{figure}[h!]
    \centering
    \includegraphics[width=0.38\linewidth]{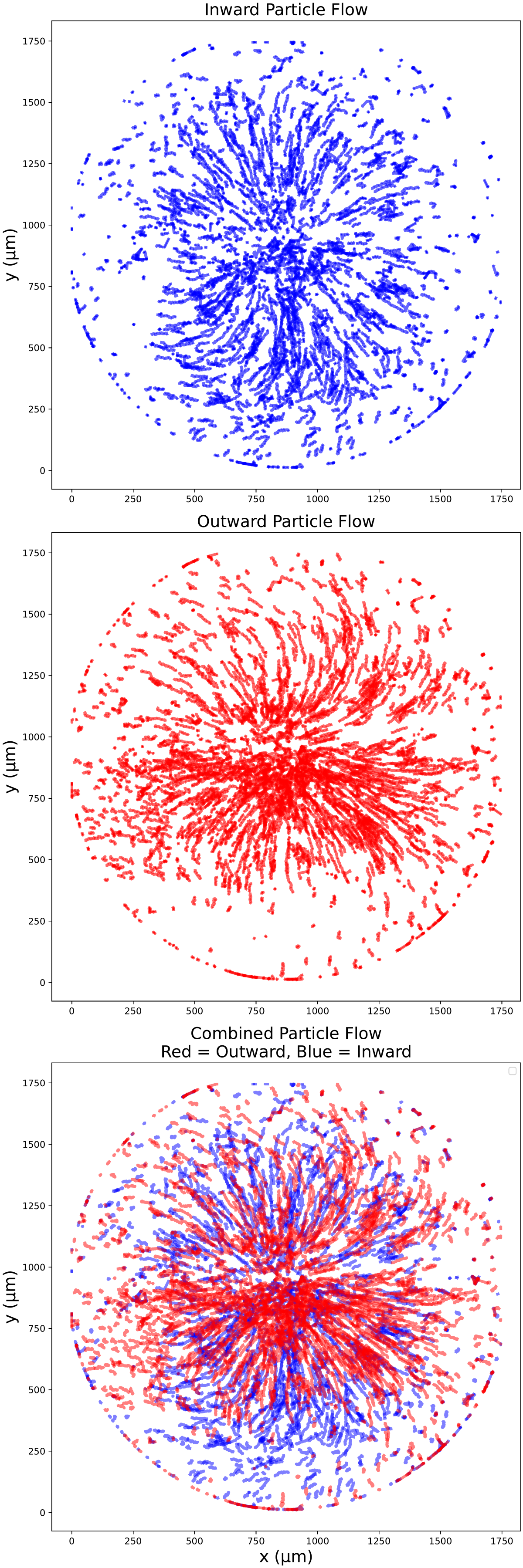}
    \caption{Flow fields inside the hydration droplet. The plots show the inward solutal Marangoni flow in blue, the outward capillary flow in red, and combined flow fields of inward and outward flows.}
    \label{Fig S1}
\end{figure}

\newpage
\subsection*{Hydration of Pure POPC Lipid Films}

\begin{figure}[h!]
    \centering
    \includegraphics[width=\linewidth]{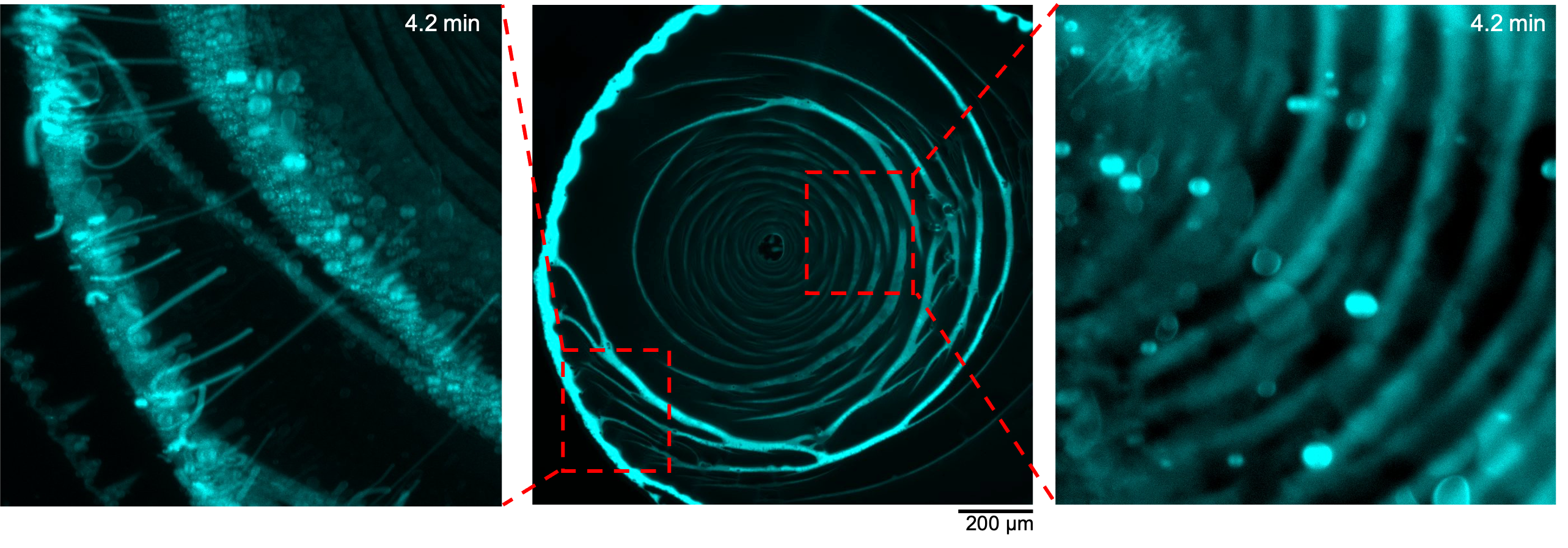}
    \caption{Fluorescence microscopy images showing the hydration of a pure POPC lipid film (5.5 mM) with a 0.2 M sucrose solution. The middle panel displays an overview of the dried deposit proior to the hydration step. The left and right panels show magnified views (corresponding to the red dashed regions) highlighting the formation of myelin figures and buds from the periphery and central regions, respectively.}
    \label{fig:enter-label}
\end{figure}

\newpage
\subsection*{In the absence of the Marangoni flow, no lipid assemblies form}
\begin{figure}[h!]
    \centering
    \includegraphics[width=\linewidth]{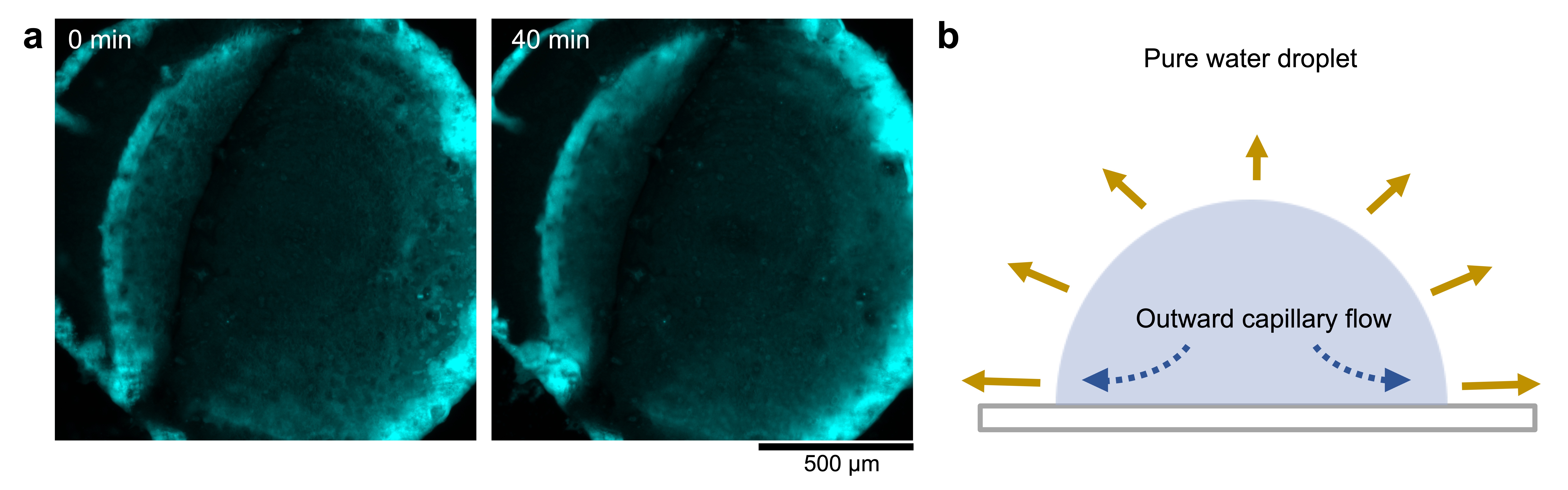}
    \caption{Hydration of the lipid film with pure water in the form of a sessile droplet. Microscopy images show that no myelin figures form on the lipid film. b) Schematic representation of the capillary flow in the pure water droplet flowing toward the contact line.}
    \label{Fig S3}
\end{figure}

Switching from a $0.2\text{ M}$ sucrose solution to pure water inherently alters multiple physical parameters at once, such as fluid viscosity, surface tension, and evaporation behavior. Nevertheless, because the dynamic viscosity of a $0.2\text{ M}$ sucrose solution remains exceptionally close to that of water ($\approx 1.1\text{ mPa}\cdot\text{s}$ at room temperature), bulk viscosity shifts are negligible and unlikely to introduce significant hydrodynamic discrepancies. In contrast, the variations in surface tension and evaporation kinetics are deliberate aspects of the design; the spatial concentration gradients arising during sessile droplet evaporation are the fundamental drivers of the solutal Marangoni flows investigated in this study.

Utilizing pure water as a control condition serves specifically to suppress this solutal Marangoni effect, allowing us to test whether lipid structures can form when solute-driven surface tension gradients are absent, rather than attempting to independently isolate every individual physical variable simultaneously.

\newpage
\subsection*{Calculation of the osmotic pressure and solutal Marangoni flow}

The solutal Marangoni numbers of the sucrose and PEG droplets were calculated using the following parameters (Table \ref{tab:params}):

\begin{table}[h!]
\centering
\caption{Parameters used for solutal Marangoni number calculation}
\begin{tabular}{@{}ll@{}}
\toprule
\textbf{Parameter} & \textbf{Value} \\
\midrule
$L$ (droplet radius) & 0.001 m \\
$\mu$ (sucrose 0.2 M) & 0.001 Pa·s \\
$\mu$ (PEG 1\% w/w) & 0.0015 Pa·s \\
$\mu$ (PEG 3\% w/w) & 0.0025 Pa·s \\
$D$ (sucrose) & $5 \times 10^{-10} \, \text{m}^2/\text{s}$ \\
$D$ (PEG) & $1 \times 10^{-10} \, \text{m}^2/\text{s}$ \\
$\dfrac{d\gamma}{dc}$ (sucrose) & $-2 \times 10^{-4} \, \text{N·m}^{-1}/(\text{mol·m}^{-3})$ \\
$\dfrac{d\gamma}{dc}$ (PEG) & $-1 \times 10^{-4} \, \text{N·m}^{-1}/(\text{mol·m}^{-3})$ \\
$\Delta c$ (edge-center) & See Table \ref{tab:results} \\
\bottomrule
\end{tabular}
\label{tab:params}
\end{table}

The surface tension sensitivity to concentration, $\dfrac{d\gamma}{dc}$, was determined from experimental values of surface tension as a function of solute concentration for sucrose and PEG-20k solutions at 25\,$^\circ$C. The reported values represent the linear slope of the surface tension-concentration relationship in the dilute concentration range relevant to this study. For sucrose (0.2 M), the value is $-2 \times 10^{-4} \, \text{N·m}^{-1}/(\text{mol·m}^{-3})$, and for PEG-20k (1\% and 3\% w/w), the value is $-1 \times 10^{-4} \, \text{N·m}^{-1}/(\text{mol·m}^{-3})$.

For sessile droplets, the concentration difference $\Delta c$ between the edge and the center is generally much smaller than the total concentration, which is due to efficient diffusive mixing and the locally confined concentration gradients near the interface. For small, highly diffusive solutes such as sucrose, the concentration gradient driving the Marangoni flow is extremely small, often less than 0.01\% of the volume concentration, since molecular diffusion quickly compensates for concentration fluctuations [1,2]. In contrast, larger polymer molecules such as PEG diffuse more slowly and can maintain larger relative concentration gradients on the order of 1–3\% of the total concentration. These differences in diffusion rate and gradient magnitude are well documented in studies of evaporating droplets [3].

The osmotic pressure, assumed edge-center concentration differences and calculated solutal Marangoni numbers for the three droplet compositions are as following:

\begin{table}[h!]
\centering
\caption{Osmotic pressure, viscosity, concentration difference, and solutal Marangoni numbers for PEG and sucrose droplets}
\begin{tabular}{@{}llccccc@{}}
\toprule
\textbf{Solution} & \textbf{Concentration} & \textbf{$\Pi$ (kPa)} &  \textbf{$\Delta c$ (\% of bulk)} & \textbf{$Ma$} \\
\midrule
Sucrose in water & 0.2 M    & 0.49  & 0.0025\% & $2.0 \times 10^3$ \\
PEG-20k in water & 1\% w/w  & 1.23  & 2.0\% & $6.7 \times 10^3$ \\
PEG-20k in water & 3\% w/w  & 3.73  & 2.0\% & $1.2 \times 10^4$ \\
\bottomrule
\end{tabular}
\label{tab:results}
\end{table}

\newpage
\newpage
\subsection*{Shear Stress Due to Marangoni Flow in Sessile Droplets on Lubricant Substrates}

We derive the shear stress distribution on a lubricated substrate beneath an evaporating sessile droplet with solutes (PEG or sucrose). The model accounts for Marangoni stresses from concentration gradients considering the lubrication theory for thin droplets. Navier slip boundary conditions and evaporation-driven singularity at the contact line are the main considerations.

The shear stress $\tau_r$ due to Marangoni flow in a sessile droplet can be modeled assuming axisymmetric flow, no-slip at the droplet base, and dominant surface tension gradient effects. We use the lubrication approximation to estimate shear stress from the surface tension gradient:

\[
\tau_r = \mu \left( \frac{du}{dy} \right)_{h=0}
\]

where, $\tau_r$ is the shear stress at radial position $r$ from the droplet center, $\mu$ is the dynamic viscosity of the liquid, $\left.\frac{du}{dy}\right|_{h=0}$ is the velocity gradient at the substrate where the lipid film is deposited. 

The velocity gradient was approximated considering the cap shape of the droplet where the height along the droplet ($h(r)$) is parabolic. Hence, $h(r)$ is the local droplet height, $r \in [0, R]$, with $R$ being the droplet base radius. Then shear stress can be calculated as:

\[
\tau_r = \frac{\mu U_r}{h_r}
\]

Where $U_r$ is the maximum inward velocity measured in the sucrose droplet (0.1 $\mu /s$). and $h(r)$ is calculated as: 
\[
h(r) = h_0 \left(1 - \left(\frac{r}{R}\right)^2\right),
\]

where $h_0$ is the droplet apex height. This expression diverges near the contact line ($r \to R$), highlighting the intense Marangoni shear near the droplet edge.
The apex height $h_0$ was considered as 0.5 $mm$ for a droplet of 2 $mm$ of radius.

\subsection*{References}

[1] Li, J.; Hong, J. Three-dimensional internal flow evolution of an evaporating droplet and its role in particle deposition pattern. Physics of Fluids 2024, 36.\\
\noindent
[2] Phan, C. M. Dissociation of ionic surfactants at the air/water interface: complete or partial? The Journal of Physical Chemistry B 2016, 120, 7681--7686.\\
\noindent
[3] Kajiya, T.; Kaneko, D.; Doi, M. Dynamical visualization of ``coffee stain phenomenon'' in droplets of polymer solution via fluorescent microscopy. Langmuir 2008, 24, 12369--12374.
\end{document}